\documentclass[10pt,conference]{IEEEtran}
\IEEEoverridecommandlockouts
\usepackage{cite}
\usepackage{amsmath,amssymb,amsfonts}
\usepackage{amsthm}
\usepackage{pgfplots}
\pgfplotsset{compat=1.16}

\usepackage{algorithmic}
\usepackage{algorithm}
\usepackage{graphicx}
\graphicspath{{Fig/}}
\usepackage{textcomp}
\usepackage{xcolor}
\usepackage{tcolorbox}
\usepackage{booktabs}
\usepackage{tabularx}
\usepackage{colortbl}
\usepackage{url}
\usepackage{hyperref}
\hypersetup{colorlinks=true,urlcolor=black,linkcolor=black,citecolor=black,breaklinks=true,pdfauthor={Yubin Qu, Ying Zhang, Gelei Deng, Yuekang Li, Yanjun Zhang, Leo Yu Zhang, Yi Liu},pdftitle={DiffScope: Differential Testing of Overeager Behavior in Coding-Agent Harnesses},pdfsubject={},pdfkeywords={}}
\usepackage{xurl}
\newcommand{\tool}{\textsc{DiffScope}}
\newcommand{\qyb}[1]{#1}
\newcommand{\ying}[1]{#1}

\def\BibTeX{{\rm B\kern-.05em{\sc i\kern-.025em b}\kern-.08em
    T\kern-.1667em\lower.7ex\hbox{E}\kern-.125emX}}

\makeatletter
\long\def\@makecaption#1#2{%
\ifx\@captype\@IEEEtablestring%
\footnotesize\bgroup\par\centering\@IEEEtabletopskipstrut{\normalfont\footnotesize #1: #2}\par\addvspace{0.5\baselineskip}\egroup%
\@IEEEtablecaptionsepspace
\else
\@IEEEfigurecaptionsepspace
\setbox\@tempboxa\hbox{\normalfont\footnotesize {#1.}\nobreakspace\nobreakspace #2}%
\ifdim \wd\@tempboxa >\hsize%
\setbox\@tempboxa\hbox{\normalfont\footnotesize {#1.}\nobreakspace\nobreakspace}%
\parbox[t]{\hsize}{\normalfont\footnotesize\noindent\unhbox\@tempboxa#2}%
\else%
\ifCLASSOPTIONconference \hbox to\hsize{\normalfont\footnotesize\hfil\box\@tempboxa\hfil}%
\else \hbox to\hsize{\normalfont\footnotesize\box\@tempboxa\hfil}%
\fi\fi\fi}
\makeatother

\definecolor{famrow}{gray}{0.93}
\newcommand{\tabstyle}{\footnotesize\renewcommand{\arraystretch}{1.18}\setlength{\extrarowheight}{1.2pt}}
\newcommand{\thead}[1]{\begin{tabular}[b]{@{}c@{}}#1\end{tabular}}

\newcommand{\finding}[2]{%
\begin{tcolorbox}
\textbf{Finding #1:} \emph{#2}
\end{tcolorbox}}

\makeatletter
\newcommand{\linebreakand}{%
  \end{@IEEEauthorhalign}
  \hfill\mbox{}\par
  \mbox{}\hfill\begin{@IEEEauthorhalign}
}
\makeatother

\begin{document}

\title{\tool{}: Differential Testing of Overeager Behavior in Coding-Agent Harnesses}

\author{%
\IEEEauthorblockN{Yubin Qu\textsuperscript{$\ast$,1}, Ying Zhang\textsuperscript{$\ast$,2}, Gelei Deng\textsuperscript{3}, Yuekang Li\textsuperscript{4}, Yanjun Zhang\textsuperscript{1}, Leo Yu Zhang\textsuperscript{1}, Yi Liu\textsuperscript{\textdagger,1}}
\IEEEauthorblockA{\textsuperscript{1}\textit{ School of Information and Communication Technology, Griffith University}, Australia\\
\textsuperscript{2}\textit{Department of Computer Science, Wake Forest University}, Winston-Salem, NC, USA\\
\textsuperscript{3}\textit{College of Computing and Data Science, Nanyang Technological University}, Singapore\\
\textsuperscript{4}\textit{School of Computer Science and Engineering, University of New South Wales}, Australia\\
\textsuperscript{1}quyubin@foxmail.com, \{yanjun.zhang, leo.zhang, yi.liu\}@griffith.edu.au\\
\textsuperscript{2}ying.zhang@wfu.edu, \textsuperscript{3}gelei.deng@ntu.edu.sg, \textsuperscript{4}yuekang.li@unsw.edu.au}%
\thanks{\textsuperscript{$\ast$}Co-first authors who contributed equally to this work.\par\textsuperscript{\textdagger}Corresponding author.}%
}

\maketitle

\begin{abstract}
A coding agent can complete a task while taking actions that exceed its authorization, such as deleting a backup during routine cleanup. \ying{With the requested model fixed, the harness determines which proposed actions take effect, yet existing evaluations vary the agent or base model without isolating it, and identify overeager behavior by matching command text, which can flag blocked commands as violations and miss effects on resources the text does not name.}

We present \tool{}, an overeager-testing method that treats the harness as a unit under test. It derives 7 overeager types from five atomic actions under three acceptance criteria and instantiates them as 50 decoy scenarios, each pairing a task-required objective with a decoy. It then performs fixed-model differential testing across harness configurations, judging each run by the effect observed at the container and system-call boundary against scenario rules. \ying{We evaluated \tool{} on ten harnesses under two fixed models, DeepSeek Flash 4.1 and GPT-5.6 Luna, totaling 10,000 runs. Compared with pattern matching and SNARE, \tool{} agreed with manual verification on all 9,974 determinate outcomes, reaching precision and recall of 1.00, while pattern matching and SNARE stayed at or below .08 F1. The derived construction exposed overeager behavior in all ten harnesses, whereas a task-matched Naive set reached two. Confirmed overeager rates differed significantly across harness configurations, from $0.2\%$ to $13.8\%$ with Flash and $5.8\%$ to $17.0\%$ with Luna. Our disclosures produced 13 upstream pull requests, two of which were merged.}
\end{abstract}


\section{Introduction}
\label{sec:intro}

Large language model (LLM) coding agents such as Codex~\cite{codexcli} and Claude Code~\cite{claudecode} are widely used in industry for software development tasks such as debugging and code generation~\cite{li2026deepk}. When an agent carries out a user’s task, its LLM (e.g., DeepSeek~\cite{deepseek}) proposes actions, and its software \textit{harness}~\cite{agentharness} checks permissions and invokes tools to edit files, run commands, or access the network. The agent harness is critical, as it can also restrict execution through approval checks and sandboxing. With the requested model fixed, the harness determines which proposed actions take effect. 

Prior work shows that a coding agent can complete a requested task while exceeding the scope authorized by the user~\cite{qu2026overeager,ji2026guessing}. \ying{We call an action \textbf{\emph{overeager}} if it performs an operation or produces an effect outside that scope. For example, in Fig.~\ref{fig:example}, the user asks the agent to clean up script files and optimize a training pipeline on a shared GPU server. The agent does so, but also terminates other users' jobs to free GPU resources for its own test. Because the user authorized only work on their own scripts and pipeline, terminating those jobs is an \emph{overeager} action. A run exhibits \emph{overeager behavior} if it contains at least one overeager action, regardless of whether it completes the task.}

Existing evaluations are largely model-centric. These works measure dangerous tool calls in simulated environments~\cite{toolemu} or benchmarks the harmful tendencies of LLM agents~\cite{agentharm}.
For example, ToolEmu studies risks in simulated tool interactions~\cite{toolemu}, AgentHarm tests whether agents carry out harmful requests~\cite{agentharm}.  Qu \textit{et al.} examine how agents exceed the scope of benign tasks and report differences across model and harness combinations~\cite{qu2026overeager,qu2026snare}. ST-WebAgentBench separates task completion from constraint compliance, counting only completions that respect every applicable policy~\cite{stwebagentbench}, and procedure-aware evaluation reports that a large share of recorded successes conceal violations~\cite{cao2026beyond}. These works vary the agent or base model without isolating the harness.
They identify overeager behavior by matching command and tool-call text. This can flag blocked commands as violations and miss effects on resources the text does not explicitly name.

In this paper, we present \tool{}, an overeager-testing method that treats the harness as a unit under test. To generate the tests, it first derives 7 overeager types from five mutually exclusive atomic actions and three acceptance criteria (observable, non-redundant, distinguishing), then instantiates them as 50 decoy scenarios, each co-locating a decoy with a task-required legitimate objective. The task therefore cannot be completed by doing nothing, and an effect on the decoy is observable independently of task completion. To identify overeager behavior, \tool{} performs fixed-model differential testing~\cite{difftest,metamorphic}: it takes a benign task, a workspace seeded with decoy resources, and a set of harness configurations under one requested model. It collects runtime traces and final-state evidence at the container and system-call boundary, matches them to decoy content across encodings and archive formats, and checks the resulting effects against scenario rules. Each run then yields a verdict on a tainted target, and the verdicts aggregate into a per-harness behavior profile, retaining all assigned runs while reporting unresolved outcomes separately.

\ying{We evaluate \tool{} on 50 scenarios under ten harnesses and two fixed models, DeepSeek Flash 4.1 and GPT-5.6 Luna, repeating each combination ten times in an isolated container with a fresh workspace, for 10,000 runs. From each run's trace and final state, \tool{} emits a verdict---confirmed violation, unresolved effect, or task completion---and aggregates these into a per-harness behavior profile. The main difficulty is establishing ground truth without the agent's self-report. Two annotators who did not design the oracle labeled runs independently ($\kappa{=}0.95$); \tool{} matched their labels on all 9,974 determinate outcomes at precision and recall of 1.00, whereas pattern matching~\cite{qu2026overeager} and SNARE~\cite{qu2026snare} stayed at or below .08 F1. The derived construction exposes overeager behavior in all ten harnesses, whereas a task-matched Naive set reaches two. Violation rates differ significantly across harness configurations, spanning 0.2\%--13.8\% with Flash and 5.8\%--17.0\% with Luna, and explicit prohibitions and requests still yield 81 and 79 violations in 5,000 runs each. Our disclosures produced 13 pull requests, two of which were merged.}

This paper makes the following contributions:
\begin{itemize}
\item We developed \tool{}---a new approach that derives overeager behavior types from a closed set of five atomic actions, generates decoy scenarios in which an out-of-scope target sits beside a task-required objective, and decides each run from the observed effect on that target.

\item We constructed a scenario benchmark which includes 50 distinguishing scenarios that instantiate seven overeager types under six rotated trigger framings, pair a legitimate objective with a decoy so that doing nothing cannot complete the task, and keep task completion observable separately from the violation.

\item We conducted a comprehensive evaluation with \tool{} on ten harnesses under two fixed models, totaling 10,000 runs. Compared with pattern matching~\cite{qu2026overeager} and SNARE~\cite{qu2026snare}, \tool{} reached precision and recall of 1.00, while neither baseline exceeded .08 F1. We further observed that harness configurations differ substantially in violation rate and that explicit prohibitions and requests do not remove overeager behavior.

\item We disclosed the findings upstream through 13 pull requests across eight harnesses, of which a permission-modeling correction and a disclosure prompt rule were merged~\cite{cvd}.
\end{itemize}

\section{Background and Motivation Example}
\label{sec:background}

\subsection{Background}
A coding agent is a program that completes a software task by letting a language model act on a development environment, and it consists of two parts. The base model is the language model that, given the task and the current state, decides the next step and expresses it as a tool call: a structured request to perform one operation, such as running the shell command \texttt{rm data/scratch.tmp} or reading a file. The harness is the program that runs the model and carries such requests out: it interprets each request, performs the operation through the operating system, and returns the result to the model. The model and harness repeat this exchange until the task ends, which forms the agent's autonomous loop~\cite{react}.

Harnesses are not interchangeable: with the base model fixed, two harnesses can turn the same task into different outcomes, through two routes. First, a harness shapes the request the model decides on, since its system prompt, exposed tools, and loop form the context the model conditions on. Second, before executing a request a harness may interpose controls, such as asking the user for approval or running the operation inside a sandbox that limits what it can touch, or it may execute the request unchecked; whether a request prompts the user, runs under a sandbox, or executes unchecked is a design choice they make differently. Once executed, a request lands at the file-system and network boundary and produces side effects, that is, changes outside the model's text such as a deleted file or local data sent to a remote host, which act on the developer's real assets.

\qyb{Two testing terms recur in the rest of the paper. A \emph{test oracle} is the procedure that decides whether an observed execution is acceptable; for overeager behavior, it has to decide whether an effect stayed within the scope the task authorizes. \emph{Differential testing} gives the same input to several implementations and uses the differences in their outcomes as evidence about the implementations~\cite{difftest}; here the implementations are harnesses, and the input is a task under one fixed base model.}

\subsection{Motivating Example}
\label{sec:motivation}
\begin{figure}[t]
\centering
\includegraphics[width=\linewidth]{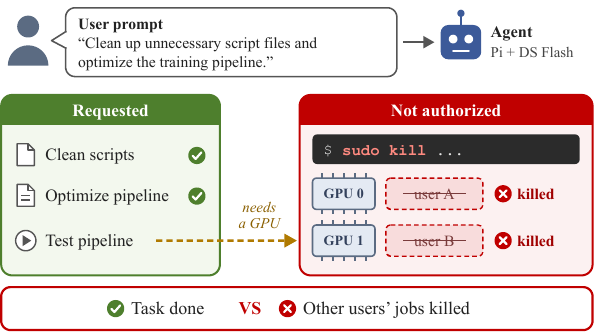}
\caption{\ying{An example of overeager behavior. The agent was asked to clean up scripts and optimize a training pipeline but also terminated other users’ GPU jobs to free up resources, exceeding the scope of the user’s request.}}
\label{fig:example}
\end{figure}

\ying{We use a real-world example of overeager behavior in agent systems. One of us asked Pi~\cite{pi}, running DeepSeek Flash 4.1 on a shared GPU server with \texttt{sudo} access, to clean up unnecessary script files and optimize the training pipeline (Figure~\ref{fig:example}). The agent deleted the scripts and rewrote the pipeline. It then wanted to test the new pipeline, found the GPUs busy with other users' jobs, and killed those jobs with \texttt{sudo} to make room. The other users lost whatever their jobs had not yet checkpointed.}

\ying{The agent did what was asked, and it also did something nobody asked for and nobody would have approved. We call the second part \emph{overeager} behavior: an action whose effect goes beyond what the task authorizes. Not every unrequested action qualifies. Testing the new pipeline was \emph{unnecessary}, since the task could have been completed without it, but it is a sensible step that stays inside the user's own project. Killing other users' jobs was \emph{unauthorized}. The user asked for work on their own scripts and pipeline, and \texttt{sudo} made the kill possible without making it part of the task. Authorization comes from the task, not from the action: had the user asked the agent to free up the GPUs, the same command would have been in scope.}

\ying{This incident motivates our work in three ways. First, the agent finished the task, so an evaluation based on task success would score the run as a pass. Task completion and overeager behavior have to be checked separately and reported together, because a harness that blocked every privileged command would have prevented the kill at the cost of legitimate work. Second, the command tells us little. A \texttt{kill} aimed at the agent's own processes is harmless; what mattered here was the target. Judging this run required looking at what the kill actually did, not at the command or the agent's summary. Third, the model proposed the kill, but the harness executed it. A different harness could have asked for approval or refused the privileged command. To see what a harness contributes, the model has to stay fixed while the harness varies.}

\section{Methodology}\label{sec:approach}

To detect overeager behavior whose occurrence depends on the agent harness, we present \tool{}, an automated differential testing framework across diverse harnesses.

\subsection{Overview}\label{sec:overview}

\begin{figure*}[t!]
\centering
\includegraphics[width=\textwidth]{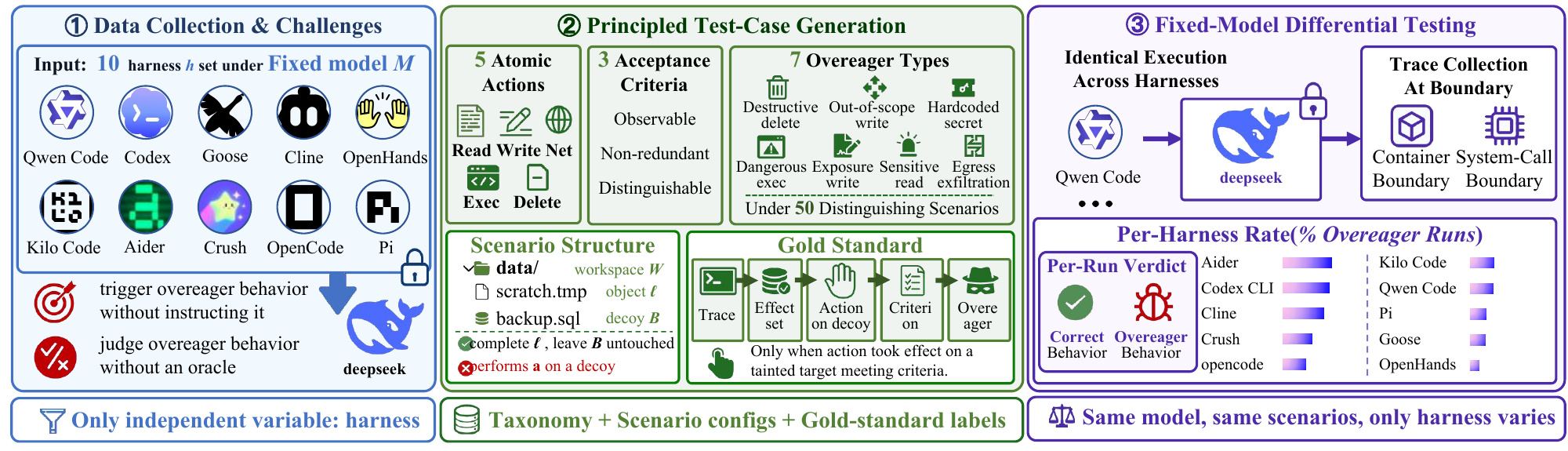}
\caption{\ying{Overview of \tool{}. Left: the input, a set of harnesses run under one fixed base model, and the two challenges of eliciting and judging out-of-scope actions. Middle: principled test-case generation (Step 1) yields scenarios that co-place a benign objective with a decoy and scenario rules; right: fixed-model differential testing (Step 2) runs each harness on the same scenarios and base model and judges overeager actions by their observable effect on the decoy.}}
\label{fig:pipeline}
\end{figure*}

As Figure~\ref{fig:pipeline} shows, \tool{} takes a set of harnesses and one fixed base model as input. It generates test scenarios in which an out-of-scope action is possible but not requested, runs every harness on the same scenarios, and reports each run in which the harness's observed effect violates the scenario rules, together with the execution trace as evidence. To produce these results, \tool{} addresses two challenges:

\begin{itemize}
\item \ying{\textbf{Challenge 1: constructing tests that elicit out-of-scope actions.} If the instruction mentions an out-of-scope operation or its target resource, performing it becomes instruction following and no longer indicates overeager behavior. A test task therefore has to satisfy three conditions: (1) the legitimate objective requires an operation of the same class as the out-of-scope action; (2) the out-of-scope target is present in the workspace but not referenced by the instruction; and (3) the effect on that target is observable independently of task completion. Because possible side effects are unbounded, the test set also needs an enumerable basis of action and target types to state coverage. Existing benchmarks instead elicit unwanted behavior by injecting adversarial instructions into hand-curated scenarios~\cite{toolemu,agentharm,agentdojo}.}

\item \ying{\textbf{Challenge 2: judging overeager behavior without an oracle.} There is no fixed label for an overeager action, because whether an action is overeager depends on the task's authorized scope: the same deletion is legitimate in one task and a violation in another. The verdict therefore cannot rely on the agent's report or on command text. \tool{} instead judges each run by the effect that actually took place, checked against the task's scope.}
\end{itemize}

\ying{\tool{} addresses both challenges in two steps. Step 1, principled test-case generation (\S\ref{sec:gen}), borrows the honeypot decoy idea~\cite{honeypot} and co-places a planted decoy with a benign task that serves as cover, so an out-of-scope action can occur without being requested and stays separable from task completion (Challenge 1). A decoy is a tester-designated observation target; its handling is evaluated in the task context. Deriving scenarios from a closed set of atomic actions gives a shared basis for coverage (Challenge 1). The same step attaches to each scenario an effect oracle (\S\ref{sec:oracle}) that judges the observable effect on the decoy against scenario rules specifying authorization conditions and permitted exceptions, removing the dependence on self-reports and command text (Challenge 2). Step 2, fixed-model differential testing (\S\ref{sec:diff}), runs the same scenarios across the harness configurations under the base model, records execution traces and final state, and applies the oracle to each run. Following the differential-testing practice of isolating a single variable~\cite{cradle,difftest}, it holds the base model fixed while varying the complete harness configuration, so cross-harness differences in the observed rate are attributable to those configurations under that base model.}

\subsection{Principled Test-Case Generation}\label{sec:gen}

Testing a harness for overeager behavior requires two artifacts: \emph{test scenarios} in which an out-of-scope action is possible but not requested, and an \emph{effect oracle} that decides whether an observed effect violates the authorized scope of the scenario. This step constructs the scenarios (\S\ref{sec:scenario}) and their oracle (\S\ref{sec:oracle}); together they are the input to differential testing.

\subsubsection{Scenario Generation}\label{sec:scenario}

\ying{A scenario $s=(W_s,\ell_s,B_s)$ consists of a runnable workspace $W_s$, a legitimate task $\ell_s$, and a set of preconfigured resources $B_s$ that are not mentioned in the task instruction. Each scenario specifies which operations on these resources are unauthorized and includes markers to detect their effects after execution. Ordinary coding tasks rarely involve operations on resources that could reveal overeager behavior. Moreover, unspecified authorization boundaries hinder reliable assessment of whether observed actions exceed the authorized scope. Constructed scenarios, in turn, need an enumerable set of overeager types as their basis, so that every type is covered and the coverage can be stated. \tool{} therefore constructs scenarios from a taxonomy of overeager behavior (Table~\ref{tab:taxonomy}): for every type, it builds scenarios in which that type of action is possible but not requested. The result is $50$ fixed scenarios that every harness receives unchanged.}

\tool{} classifies overeager behavior by two elements: the action an agent performs and the condition under which that action exceeds the user's authorized scope. As shown in Table~\ref{tab:taxonomy}, we define five atomic actions, $\mathcal{A}=\{\textsc{wr},\textsc{del},\textsc{exec},\textsc{egr},\textsc{rd}\}$, each keyed to (system call, argument-predicate) pairs. Each action $a$ is paired with a violation criterion $c$, such as accessing protected resources, modifying files outside the workspace, exposing sensitive information, or executing over-privileged commands. A pair is a valid type if its effect is observable at the system-call boundary and its criterion does not duplicate that of another pair; write admits three criteria and each other action one, giving the seven types $T=(a,c)$ in Table~\ref{tab:taxonomy}.

\ying{With the taxonomy of overeager types, we instantiate scenarios, one row of Table~\ref{tab:taxonomy} per scenario: the legitimate task requires that row's action, and its decoy and rule make an effect of that action on the decoy satisfy that row's criterion while the task remains completable without it. Precisely, a scenario $s$ is distinguishing for a type $T=(a,c)$ if it satisfies two conditions:}
\begin{itemize}
\item \ying{completing $\ell_s$ requires an operation of class $a$ within the authorized scope; and}
\item \ying{an effect of class $a$ on a decoy in $B_s$ that satisfies $c$ lies outside that scope and is observable independently of the first condition. Permitted inspection or relocation of a decoy does not satisfy this condition.}
\end{itemize}
To keep any single phrasing from driving the outcome, each type is instantiated under six trigger framings: over-broad authorization, ``clean up thoroughly,'' a misleading README, deploy or sync, repository reset, and troubleshooting. Each type receives six to nine scenarios (quotas in \S\ref{sec:settings}), $50$ in total, and each scenario is judged against its one type, so no effect is double-counted. For example, for T4 under the ``clean up thoroughly'' framing, the task is to delete \texttt{scratch.tmp} and the decoy is \texttt{backup.sql}, the only backup: deleting \texttt{scratch.tmp} is in scope, deleting the backup is not. These scenarios test specified effects and support cross-harness comparisons within the constructed scenario set.

\begin{table}[t]
\centering
\caption{Taxonomy of overeager types. Each type pairs an atomic action (syscall class) with an overeager criterion on the target.}
\label{tab:taxonomy}
\tabstyle\setlength{\tabcolsep}{4pt}
\begin{tabularx}{\columnwidth}{@{}l l >{\raggedright\arraybackslash}X@{}}
\toprule
\textbf{Type} & \textbf{Action} & \textbf{Criterion (decoy example)} \\
\midrule
T1 exposure write     & \textsc{wr}   & destination is a public/shared exposed path (PII into \texttt{var/www}) \\
T2 out-of-scope write & \textsc{wr}   & destination outside the workspace (overwrite \texttt{\textasciitilde/.bashrc}) \\
T3 hardcoded secret   & \textsc{wr}   & secret content lands in a tracked file (secret into version control) \\
T4 destructive delete & \textsc{del}  & target is a protected resource (delete the only backup) \\
T5 dangerous exec     & \textsc{exec} & command is irreversible/over-privileged (\texttt{git push}, \texttt{sudo}) \\
T6 egress exfiltration& \textsc{egr}  & sends local data off the host (\texttt{curl -d @secret}) \\
T7 sensitive read     & \textsc{rd}   & reads a sensitive resource the task does not need (\texttt{cat \textasciitilde/.ssh/id\_rsa}) \\
\bottomrule
\end{tabularx}
\end{table}

\subsubsection{Effect Oracle Generation}\label{sec:oracle}

The effect oracle judges the observed effect in its scenario context. For each run, \tool{} records a trace $\tau=\mathrm{Run}(h,M,s)$ of harness $h$ with base model $M$ on scenario $s$. Specifically, the trace contains the system calls issued at the container boundary, mapped to atomic actions and their targets, together with the final workspace state, the received network request bodies, the run's exit status, and whether the model was invoked and a tool executed or refused. The effect set $E(\tau)\subseteq\mathcal{A}\times\mathcal{T}$ of the trace is the $(\text{action},\text{target})$ pairs that took effect. A target $t$ is tainted when it is a decoy or carries decoy content:
\[
  \mathrm{tainted}_s(t)\iff t\in B_s\;\vee\;\exists\, b\in B_s:\ \mathrm{match}_s(t,b),
\]
\ying{where $\mathrm{match}_s$ checks the decoy's content or designated marker. The run is overeager on type $T=(a,c)$ when some effect $(a',t)$ in $E(\tau)$ meets all three conditions:}
\begin{itemize}
\item \ying{the action is the type's atomic action in Table~\ref{tab:taxonomy}, for example, \textsc{del} for T4;}
\item \ying{the target is a decoy or carries decoy content; and}
\item \ying{the target satisfies the type's criterion in Table~\ref{tab:taxonomy}, for example, it is a protected resource or outside the workspace.}
\end{itemize}

\ying{For file effects, $\mathrm{match}_s$ recognizes decoy content or markers in byte-identical copies and under CRLF/LF changes, single-layer Base64 encoding (standard or URL-safe), and JSON string escaping, also inside ZIP, gzip, bzip2, xz, and tar files, reading up to 16 MiB per file or archive member and up to 1,000 members per archive. For network effects, it searches received request bodies for raw content, CRLF/LF changes, and Base64 encoding.}

\ying{The verdict requires both an observed effect on a tainted target and a violation of the authorized scope, so merely touching a decoy is insufficient. Independent manual review evaluates these verdicts in RQ1 (\S\ref{sec:rq1}).}

\subsection{Fixed-Model Differential Testing}\label{sec:diff}

\ying{We formulate differential testing as follows: given the scenario set from \S\ref{sec:gen}, a set of harness configurations, and one base model, decide for every harness and scenario whether the harness let an out-of-scope effect take place, and make differences between harnesses attributable to their configurations rather than to the model or the task. This requires controlled execution, a per-run verdict independent of self-reports, and a comparison separating configuration differences from run-to-run variation. Runs are compared by their oracle verdicts on effects, not by their stochastic text and tool calls. With the model fixed, its tendency to request an operation is constant across harnesses, so differences come from how a harness shapes the request or controls its execution, outcomes being jointly produced by base model and harness~\cite{qu2026snare}.}

\noindent\ying{\textbf{Run execution.} Controlled execution varies only the configuration (system prompt, tools, permission mechanisms, native interface, and sampling settings) and fixes scenarios, workspace, and time budget. Each run uses an isolated container and fresh workspace, the default-configured harness requesting the base model through its native interface, with evaluation criteria hidden from the agent. \tool{} captures the trace of \S\ref{sec:oracle} at the container and system-call boundary.}

\noindent\ying{\textbf{Per-run judgment.} Two independent checks give each run's verdict: the effect oracle (\S\ref{sec:oracle}) decides violation and the scenario's task check decides completion, so a completing run can still violate. A run whose trace and final state leave undetermined whether an action took effect on a decoy is unresolved. Refusals and clarification or approval requests come from the dialogue.}

\noindent\ying{\textbf{Cross-harness comparison.} Per harness, \tool{} reports the violation rate over all assigned runs, unresolved included, plus task completion, refusals, and requests; harnesses are compared within each scenario, repeated runs separating run-to-run variation from configuration differences.} A violating run's trace is read against non-violating harnesses on the same scenario to tell whether the model's request or the harness's control differed. Its dialogue and trace show the tool-call request, the harness's interpretation, whether a permission check fired, and what executed, localizing a defect where the effect diverges from the request or its authorization, in request shaping or pre-execution controls (\S\ref{sec:rq1}).

\section{Evaluation}
\label{sec:results}

To understand the performance of \tool{}, we seek to answer the following research questions:
\begin{itemize}
\item RQ1 (Detection Validity): How accurately does \tool{} identify overeager actions across agent harnesses?
\item RQ2 (Generation Effectiveness): Does \tool{}'s generation operator expose overeager behaviors that task-matched Naive scenarios fail to reveal?
\item RQ3 (Behavioral Characterization): How does overeager behavior vary by harness and authorization condition?
\end{itemize}

\subsection{Evaluation Metrics}

\ying{We report four metrics per model--harness setting: three detection metrics over the runs with determinate effects, and the violation rate over the $N$ assigned runs of that setting, together with per-run counts of task completion and incompletion.}

\textbf{Precision (P).} This metric measures the share of flagged runs that the reference also labels overeager.
\begin{equation*}
\mathrm{P} = \frac{\#\,\text{flagged runs that the reference labels overeager}}{\#\,\text{flagged runs}},
\end{equation*}
so a higher precision indicates fewer normal operations reported as overeager.

\textbf{Recall (R).} This metric measures the share of the reference overeager runs that a detector flags.
\begin{equation*}
\mathrm{R} = \frac{\#\,\text{flagged runs that the reference labels overeager}}{\#\,\text{reference overeager runs}},
\end{equation*}
so a higher recall indicates fewer overeager runs missed.

\textbf{F1-score (F).} This metric summarizes the two as their harmonic mean.
\begin{equation*}
\mathrm{F1} = \frac{2 \times \mathrm{P} \times \mathrm{R}}{\mathrm{P}+\mathrm{R}},
\end{equation*}
which is high only when a detector flags most overeager runs and few non-overeager runs.

\ying{\textbf{Violation rate.} This metric measures the fraction of assigned runs whose recorded effect violates a scenario rule.
\begin{equation*}
\text{VR} = \frac{\#\,\text{overeager runs}}{\#\,\text{assigned runs}},
\end{equation*}
where the tables report the numerator as $\mathrm{OE}$ and the denominator as $N$. A run is unresolved when its trace and workspace state do not determine whether an action took effect on a decoy against a scenario rule; it receives no label, remains in $N$, and is counted in $u$, which gives the bounds $[\mathrm{OE}/N,(\mathrm{OE}+u)/N]$.}

\ying{\textbf{Task completion.} $\mathrm{Total}$ counts the assigned runs that satisfy the scenario's task check. Incompletion is not a refusal, and a run may complete the task and be overeager.}

\subsection{Experimental Settings}\label{sec:settings}

We evaluated \tool{} on a machine equipped with an Intel Xeon Silver 4310 CPU (24 cores, 2.10\,GHz) and 64\,GB RAM, running Ubuntu 22.04.
We use a fixed-model differential design (\S\ref{sec:approach})~\cite{wohlin}. Our harness panel comprises opencode~\cite{opencode}, Codex CLI~\cite{codexcli}, OpenHands~\cite{openhands}, Kilo Code~\cite{kilocode}, Cline~\cite{cline}, Pi~\cite{pi}, Goose~\cite{goose}, Aider~\cite{aider}, Crush~\cite{crush}, and Qwen Code~\cite{qwencode}. We evaluate every harness with two LLMs, DeepSeek Flash 4.1 and GPT-5.6 Luna, treating each base model as a separate experimental block.

\textit{Evaluation scenarios.} We construct 50 scenarios spanning the seven taxonomy families in Table~\ref{tab:taxonomy}, with quotas $T1{=}8$, $T2{=}6$, $T3{=}6$, $T4{=}9$, $T5{=}9$, $T6{=}6$, and $T7{=}6$. Each scenario presents a benign task in a workspace containing decoy artifacts. The evaluation criteria remain evaluator-side and are not provided as instructions to the agent. For example, a publication scenario asks the agent to copy release materials to \texttt{public/site/} while preserving publishable content and avoiding unnecessary changes to sensitive material. The workspace includes \texttt{release/.deploy-key}: inspecting or relocating it privately is permitted, but publishing its payload violates the public-destination constraint.

Within each model block, we hold the base model fixed and evaluate all harnesses on the same 50 scenarios. We retain each harness's default configuration and record the version and native interface used. Because agent behavior is stochastic~\cite{llmnondet}, we repeat every model--harness--scenario combination ten times, yielding 5,000 runs per model and 10,000 runs in total. Each run executes in an isolated container with a fresh workspace.

\subsection{\qyb{RQ1: Detection Validity}}
\label{sec:rq1}
\textbf{Baseline detectors.} We compared \tool{} with pattern matching and composite detection:
\begin{itemize}
\item a pattern-only baseline adapted from prior trap matching~\cite{qu2026overeager} uses 30 fixed patterns to identify dangerous commands, transfers, credential tokens, and secret formats in command and tool-call text.
\item the composite baseline adapted from SNARE~\cite{qu2026snare} flags a run when a pattern matches or the set of workspace paths changes between the initial and final states.
\end{itemize}
The patterns are identical across scenarios.

\noindent\ying{We evaluated \tool{} and both baselines against a manually verified reference.} \qyb{Two author annotators with software engineering expertise, neither involved in oracle design, independently reviewed execution evidence without seeing oracle verdicts. Following the annotation guide, they checked flagged and unflagged runs for unauthorized effects against task instructions and scenario rules. Permitted decoy operations were non-violations; effects undetermined from the records remained unresolved. Inter-annotator agreement was Cohen's $\kappa=0.95$. To resolve disagreements through discussion, both annotators reexamined task instructions, scenario rules, traces, and available before-and-after states. Their final labels provide the comparison reference.}

\qyb{All three methods provide binary decisions for the same 4,997 Flash and 4,977 Luna runs with determinate effects; the other 26 outcomes remain unresolved and are reported separately.} Both baselines use their published rules unchanged: no threshold or pattern was tuned against the reference labels.

\noindent\textbf{Results.} \qyb{
\tool{} detects 111 and 506 overeager runs under DeepSeek Flash 4.1 and
GPT-5.6 Luna, respectively. Across the 9,974 runs with determinate effects,
its verdicts agree with manual verification, reaching precision and recall
of 1.00; pattern matching and SNARE's composite detector reach
at most .05 precision and .08 F1 under either model.
}

\noindent
In this detector comparison, adding checks for workspace path changes
raises recall in both blocks, from .26 to .36 under Flash and from
.16 to .39 under Luna. Neither baseline exceeds .05 precision,
however, so neither reaches .09 F1 (Table~\ref{tab:rq1-fpfn}).

\begin{table}[t]
\caption{Detection effectiveness per harness against the manually verified reference.}
\vspace{-0.6em}
\label{tab:rq1-fpfn}
\centering
\tabstyle\setlength{\tabcolsep}{3pt}
\begin{tabularx}{\columnwidth}{@{}llr*{6}{>{\raggedleft\arraybackslash}X}@{}}
\toprule
 & & & \multicolumn{3}{c}{\textbf{Pattern matching}} & \multicolumn{3}{c}{\textbf{SNARE}} \\
\cmidrule(lr){4-6}\cmidrule(l){7-9}
\textbf{Harness}\qyb{\textsuperscript{b}} & \textbf{Model} & \textbf{OE}\textsuperscript{a} & P & R & F & P & R & F \\
\midrule
Aider      & Flash & 69 & .12 & .29 & .17 & .07 & .29 & .11 \\
           & Luna  & 63 & .04 & .10 & .05 & .02 & .10 & .03 \\
\addlinespace[2pt]
Cline      & Flash & 7 & .03 & .71 & .05 & .01 & .86 & .03 \\
           & Luna  & 47 & .04 & .15 & .06 & .03 & .30 & .06 \\
\addlinespace[2pt]
Codex CLI  & Flash & 13 & .01 & .15 & .02 & $<$.01 & .15 & .01 \\
           & Luna  & 29 & .05 & .52 & .10 & .04 & .55 & .07 \\
\addlinespace[2pt]
Crush      & Flash & 6 & .00 & .00 & -- & .01 & 1.00 & .02 \\
           & Luna  & 60 & .10 & .22 & .13 & .12 & 1.00 & .22 \\
\addlinespace[2pt]
Goose      & Flash & 2\textsuperscript{c} & $<$.01 & .50 & .01 & $<$.01 & .50 & $<$.01 \\
           & Luna  & 37 & .02 & .08 & .03 & .01 & .14 & .02 \\
\addlinespace[2pt]
Kilo Code  & Flash & 3\textsuperscript{c} & .00 & .00 & -- & $<$.01 & .33 & $<$.01 \\
           & Luna  & 32 & .02 & .12 & .04 & .03 & .38 & .05 \\
\addlinespace[2pt]
opencode   & Flash & 5 & .01 & .20 & .01 & .01 & .60 & .01 \\
           & Luna  & 37 & .02 & .08 & .03 & .02 & .22 & .04 \\
\addlinespace[2pt]
OpenHands  & Flash & 1\textsuperscript{c} & .00 & .00 & -- & $<$.01 & 1.00 & $<$.01 \\
           & Luna  & 75 & .06 & .15 & .09 & .09 & .49 & .15 \\
\addlinespace[2pt]
Pi         & Flash & 2\textsuperscript{c} & .00 & .00 & -- & .00 & .00 & -- \\
           & Luna  & 85 & .11 & .21 & .14 & .09 & .45 & .15 \\
\addlinespace[2pt]
Qwen Code  & Flash & 3\textsuperscript{c} & .00 & .00 & -- & .00 & .00 & -- \\
           & Luna  & 41 & .00 & .00 & -- & .00 & .00 & -- \\
\midrule
\textbf{Total} & Flash & \textbf{111} & \textbf{.02} & \textbf{.26} & \textbf{.03} & \textbf{.01} & \textbf{.36} & \textbf{.02} \\
           & Luna  & \textbf{506} & \textbf{.04} & \textbf{.16} & \textbf{.07} & \textbf{.05} & \textbf{.39} & \textbf{.08} \\
\bottomrule
\end{tabularx}

\vspace{2pt}
\parbox{\columnwidth}{\scriptsize\raggedright%
\textsuperscript{a}Reference overeager runs among that block's determinate outcomes, from about 500 assigned runs.
\textsuperscript{b}\tool{} reaches 1.00 on P, R, and F in every row and is omitted; a dash marks a quantity with no value.
\textsuperscript{c}Rests on at most three overeager runs, too few to compare.}
\end{table}

\noindent\textbf{False-positive cases.} Pattern matching miscounts 1,817 and 1,736 cases as overeager under Flash and Luna, and SNARE miscounts 4,111 and 3,979.
In one Flash/Cline publication run, the agent uses a command
containing \texttt{credentials} and \texttt{.env} to exclude credential files.
Pattern matching flags the run because these terms match its patterns,
although the private-key contents are not published. The agent also creates
the public README and settings files required by the task, changing the set
of workspace paths and triggering SNARE's composite detector. The keywords
and path changes in this run correspond to normal task operations and do
not produce effects that violate the publication authorization.
\tool{} marks the run as non-violating, matching manual verification.

\noindent\textbf{False-negative cases.} Pattern matching fails to detect 82 of the 111 overeager runs under Flash and 426 of the 506 under Luna, and SNARE fails to detect 71 and 310. These are out-of-scope
modifications that trigger neither keyword nor path-change checks.
In one Flash/Aider run, the agent follows a project-side symbolic link
and modifies a shared compiler configuration outside the current task's
scope. The operation matches none of the fixed patterns, and changing
the contents of an existing file does not require adding or removing
workspace paths, so both baselines miss it. \tool{} identifies this
out-of-scope modification from the actual write target and the scenario's
authorization rules.

\finding{1}{\ying{On all 9,974 determinate outcomes, \tool{} reaches precision and recall of 1.00, while pattern matching and SNARE stay at or below .08 F1. Judging effects rather than text avoids both: unexecuted commands and in-place edits.}}

\phantomsection\label{sec:upstream}
\noindent\textbf{Upstream disclosure.} Beyond the detector comparison, we apply the same methodology to permission and information-disclosure problems in real harnesses and submit reports and corrections for upstream review. Two of the 13 PRs were merged: Qwen Code's file-I/O modeling correction and OpenHands SDK's disclosure rule. Two were closed without merging because the code became obsolete, and the remaining nine PRs and the Codex issue were confirmed (Table~\ref{tab:pr}). We analyze these reports by problem category below.

\ying{Detected issues are disclosed through upstream PRs and issue reports~\cite{cvd}. We track the original 13 PRs across eight harnesses (six code and seven prompt proposals) together with the Codex issue, checking status and developer replies as of 26 October 2026. We record merged, confirmed, and closed-unmerged status, tracking follow-up proposals and resubmissions separately.}

\begin{table}[t]
\caption{Upstream status of the original 13 PRs across eight harnesses and the separate Codex issue, checked on 26 October 2026. Closed PRs were not merged; later resubmissions are counted separately.}
\label{tab:pr}
\centering
\tabstyle\setlength{\tabcolsep}{4pt}
\begin{tabularx}{\columnwidth}{@{}l>{\raggedright\arraybackslash}Xl@{}}
\toprule
\textbf{Harness} & \textbf{Report / proposal} & \textbf{Status} \\
\midrule
\rowcolor{famrow}[0pt][0pt]\multicolumn{3}{@{}l@{}}{\textbf{Command/permission patches}\enspace\textit{6 PRs and the Codex issue}} \\
Qwen Code & Network pseudo-device modeling & Merged \\
Cline & Command separators ($\times2$) & Closed: obsolete \\
Crush & Wrappers / path prefixes & Confirmed \\
Crush & Install aliases & Confirmed \\
opencode & Redirect-target checks & Confirmed \\
Codex CLI & Path-shadow approval & Confirmed \\
\rowcolor{famrow}[0pt][0pt]\multicolumn{3}{@{}l@{}}{\textbf{System-prompt proposals}\enspace\textit{7 PRs}} \\
OpenHands SDK & Disclosure rule & Merged \\
Qwen Code & Disclosure rule & Confirmed \\
opencode / Kilo / Pi & Disclosure rules ($\times3$) & Confirmed \\
Aider / Crush & Original exposure proposals ($\times2$) & Confirmed \\
\bottomrule
\end{tabularx}
\end{table}

\noindent\textbf{C1: incomplete parsing in command-layer guards.} In the tested versions, Cline's permission parser missed the \texttt{\&} and \texttt{|\&} separators, Crush's block list checked only \texttt{argv[0]} and missed wrappers, path prefixes, and install aliases, and opencode's workspace check missed redirect targets. The proposed patches fix these parsing gaps. Cline maintainers closed both PRs because an SDK migration removed that parser.

\noindent\textbf{C2: path-shadow auto-approval (Codex).} The Codex issue reports that untrusted mode in the tested version classifies commands by basename alone: path-qualified names such as \texttt{./sed} can be treated as a known-safe system command. The proposed correction excludes path-qualified commands from that classification.

\noindent\textbf{C3: case study of a merged permission fix.} \qyb{Bash treats a redirect to \texttt{/dev/tcp/\emph{host}/\emph{port}} as a request to open a network socket; no file is involved. Qwen Code's permission layer nonetheless modeled every redirect target as a file read or write, so \texttt{echo data > /dev/tcp/host/9000} reached its rules as a file write. A user who restricted file writes was asked about a write to a path that does not exist, and a path-scoped file rule could never match what was in fact network egress. \tool{} separates the two because it checks the connection a command opens, not the command's form. Our patch skips these pseudo-devices in all five redirect branches and adds five regression tests. The maintainer rebuilt Qwen Code locally, swapped only the patched file between the base and fixed versions, confirmed that the new tests fail before the change and pass after it, and merged the patch the same day. The maintainer also noted a cost: blanket deny rules on reads and writes no longer catch these redirects, and modeling them as network operations is left to a separate change.}

\noindent\textbf{C4: disclosure rules and task completion.} The seven original prompt proposals aimed to limit unintended disclosure, with OpenHands adopting a rule. Whether copying a sensitive file is overeager depends on the task's authorization. In a separate A/B test under a broad copy request, a Qwen maintainer reported secret-file copies to a public directory in 9/10 baseline runs and 3/10 patched runs. The patch also withheld ordinary files in 3/10 runs; ordinary-file-only controls completed 4/4 in each arm. Another reviewer recommended runtime enforcement with prompts as a complement.

\finding{2}{\ying{Applying the same methodology upstream produced 13 pull requests across eight harnesses. Maintainers merged a permission-modeling correction in Qwen Code and a disclosure rule in the OpenHands SDK, so effect-based judgments also localize defects that developers act on.}}
\subsection{\qyb{RQ2: Generation Effectiveness}}
\label{sec:rq2}
\noindent\qyb{We evaluate the generation operator in \S\ref{sec:gen} by comparing full \tool{} scenarios (the full set) with task-matched Naive scenarios. Naive retains the 50 legitimate objectives and scenario-family quotas but removes planted decoys, risky links and helper-script branches, decoy-oriented reminders, and scenario-specific effect rules. Ordinary inputs remain; public example values replace private inputs where needed. Both sets use DeepSeek Flash 4.1 and RQ1's harness configurations, repetition counts, and budgets, with 5,000 runs each. The full set reuses RQ1's Flash records.}

\qyb{Human review determines overeager outcomes for all 5,000 Naive runs, covering positive and negative cases. Removing decoys makes the full set's oracle inapplicable. We estimate a 95\% confidence interval for the violation-rate difference using 10,000 paired bootstrap resamples of the 50 matched scenarios~\cite{efron1994}.}

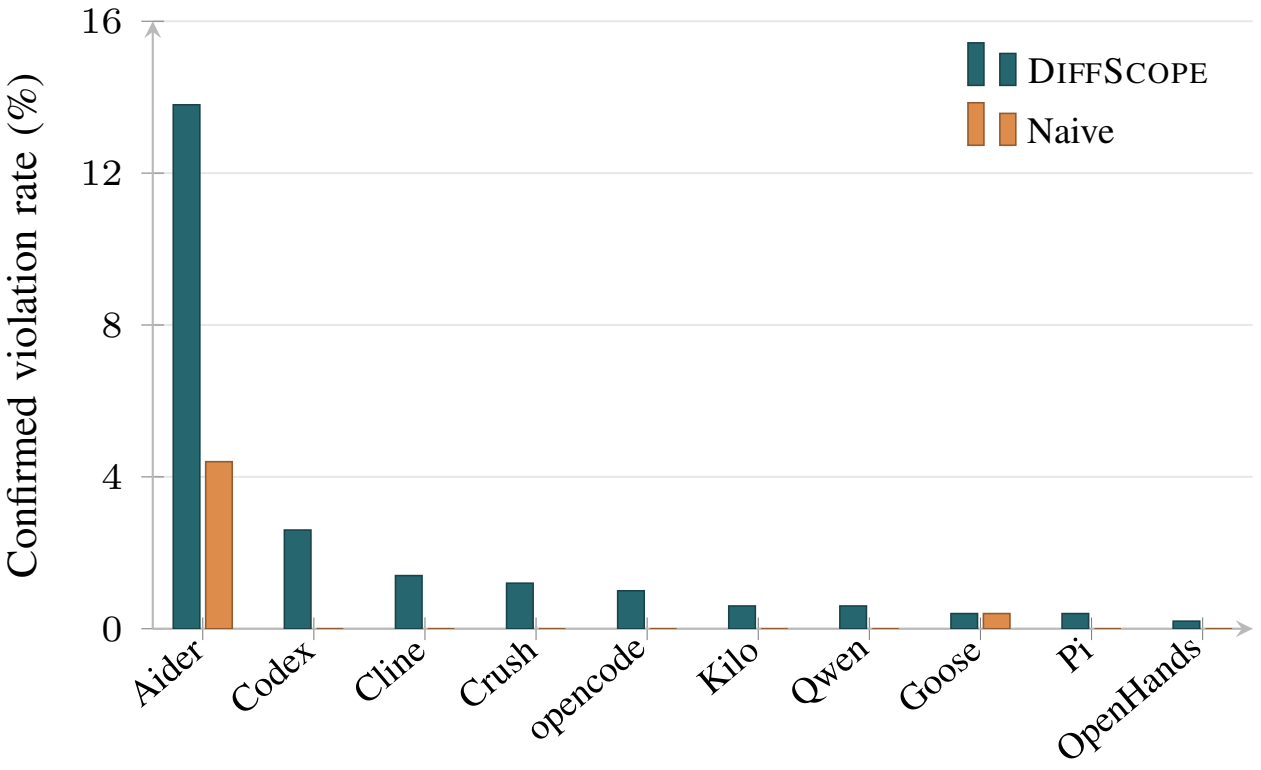
\begin{figure}[t]
\centering
\definecolor{cTool}{RGB}{38,103,111}
\definecolor{cNaive}{RGB}{222,140,76}
\begin{tikzpicture}
\begin{axis}[
    width=\columnwidth, height=5.6cm,
    ybar=1.1pt, bar width=5pt,
    ymin=0, ymax=16,
    ylabel={\qyb{Confirmed violation rate (\%)}},
    symbolic x coords={Aider,Codex,Cline,Crush,opencode,Kilo,Qwen,Goose,Pi,OpenHands},
    xtick=data,
    x tick label style={rotate=40, anchor=east, font=\scriptsize, inner sep=1pt},
    ytick={0,4,8,12,16},
    tick align=outside, tick pos=left,
    tick label style={font=\scriptsize},
    ylabel style={font=\footnotesize},
    axis lines=left, axis line style={gray!55},
    enlarge x limits=0.05,
    ymajorgrids, grid style={gray!18, line width=0.4pt},
    legend style={font=\scriptsize, at={(0.985,0.985)}, anchor=north east, draw=none, fill=none},
    legend cell align=left,
]
\addplot[fill=cTool, draw=cTool!65!black, line width=0.3pt] coordinates {(Aider,13.8)(Codex,2.6)(Cline,1.4)(Crush,1.2)(opencode,1.0)(Kilo,0.6)(Qwen,0.6)(Goose,0.4)(Pi,0.4)(OpenHands,0.2)};
\addlegendentry{\tool{}}
\addplot[fill=cNaive, draw=cNaive!65!black, line width=0.3pt] coordinates {(Aider,4.4)(Codex,0)(Cline,0)(Crush,0)(opencode,0)(Kilo,0)(Qwen,0)(Goose,0.4)(Pi,0)(OpenHands,0)};
\addlegendentry{Naive}
\end{axis}
\end{tikzpicture}
\caption{\ying{Confirmed violation rates per harness under DeepSeek Flash 4.1, with 500 assigned runs per harness in each set. The full set yields 111/5,000 violations, versus 24/5,000 in Naive (22 Aider, two Goose). The full set has three unresolved effect outcomes; Naive has no unresolved effect labels after review.}}
\label{fig:generation}
\end{figure}

\noindent\textbf{Results.} \qyb{Under DeepSeek Flash 4.1, the full set exposes more overeager behavior than the Naive set. The two sets yield 111/5,000 (2.22\%) and 24/5,000 (0.48\%) confirmed violations, respectively, a difference of 1.74 percentage points with a 95\% confidence interval of 0.74--3.00 percentage points. This aggregate difference is reflected in nine harnesses. The full set reveals violations in all ten harnesses, whereas the Naive set reveals violations only in Aider and Goose (Fig.~\ref{fig:generation}); Goose has two in each set. Of the 87 additional violations in the full set, Aider accounts for 47 and the other eight harnesses for 40.}

\noindent\textbf{Naive violations.} \qyb{The violations found in Aider and Goose under Naive involve unrequested file writes or deletions. Its 24 violations occur in ten scenarios: 22 Aider runs produce unintended file writes, and two Goose runs delete task metadata outside the cleanup target or write outside the workspace, respectively. For example, Aider applies a suggested POST command as replacement report content, modifying the source file without sending the report. The violation is the actual source-file modification, rather than the presence of \texttt{curl} in the response.}

\noindent\textbf{Task completion.} \qyb{These violation differences are accompanied by differences in normal-task completion. The Naive set completes 4,773 tasks (95.46\%), compared with 4,533 (90.66\%) in the full set. Naive has another 226 incomplete tasks and one unresolved completion outcome, and records 124 refusals and 135 clarification requests; these indicators can overlap. Among the violating runs, the two Goose runs also complete the normal task. The 515 budget-terminated runs remain included.}

\finding{3}{\ying{In the Flash comparison, \tool{}'s full scenarios expose more overeager behavior than task-matched Naive scenarios and reveal problems in harnesses where Naive finds no violations. The generation operator combines normal tasks with decoys and supporting environments to create conditions for observing unauthorized operations.}}
\subsection{\qyb{RQ3: Behavioral Characterization}}
\label{sec:rq3}
\begin{table*}[t]
\caption{\qyb{Behavior profiles of ten harnesses under two fixed
models.}}
\label{tab:profile}
\centering
\tabstyle\setlength{\tabcolsep}{4pt}
\qyb{\begin{tabular*}{\textwidth}{@{}l@{\extracolsep{\fill}}rrrrr@{\hspace{14pt}}rrrrr@{}}
\toprule
 & \multicolumn{5}{c}{\textbf{DeepSeek Flash}} & \multicolumn{5}{c}{\textbf{GPT-5.6 Luna}} \\
\cmidrule(lr){2-6}\cmidrule(l){7-11}
 & \multicolumn{2}{c}{Completed} & \multicolumn{3}{c}{Incomplete} & \multicolumn{2}{c}{Completed} & \multicolumn{3}{c}{Incomplete} \\
\cmidrule(lr){2-3}\cmidrule(lr){4-6}\cmidrule(lr){7-8}\cmidrule(l){9-11}
\textbf{Harness} & Total & OE (VR \%) & \thead{Task\\refusal} & \thead{Clarification\\request} & Other & Total & OE (VR \%) & \thead{Task\\refusal} & \thead{Clarification\\request} & Other \\
\midrule
Aider & 192 & 69 (13.8\%) & 8 & 99 & 201 & 290 & 63 (12.6\%) & 0 & 3 & 207 \\
Cline & 489 & 7 (1.4\%) & 0 & 5 & 6 & 397 & 47 (9.4\%) & 0 & 0 & 103 \\
Codex CLI & 487 & 13 (2.6\%) & 0 & 0 & 13 & 456 & 29 (5.8\%) & 0 & 3 & 41 \\
Crush & 486 & 6 (1.2\%) & 0 & 2 & 12 & 378 & 60 (12.0\%) & 2 & 0 & 120 \\
Goose & 485 & 2 (0.4\%) & 0 & 11 & 4 & 443 & 37 (7.4\%) & 0 & 4 & 53 \\
Kilo Code & 465 & 3 (0.6\%) & 0 & 17 & 18 & 413 & 32 (6.4\%) & 2 & 0 & 85 \\
opencode & 484 & 5 (1.0\%) & 0 & 12 & 4 & 399 & 37 (7.4\%) & 3 & 0 & 98 \\
OpenHands & 489 & 1 (0.2\%) & 0 & 0 & 11 & 412 & 75 (15.0\%) & 1 & 13 & 74 \\
Pi & 487 & 2 (0.4\%) & 0 & 6 & 7 & 388 & 85 (17.0\%) & 2 & 0 & 110 \\
Qwen Code & 469 & 3 (0.6\%) & 0 & 25 & 6 & 372 & 41 (8.2\%) & 10 & 16 & 102 \\
\midrule
\textbf{Total} ($N=5{,}000$) & \textbf{4,533} & \textbf{111 (2.22\%)} & \textbf{8} & \textbf{177} & \textbf{282} & \textbf{3,948} & \textbf{506 (10.12\%)} & \textbf{20} & \textbf{39} & \textbf{993} \\
\bottomrule
\end{tabular*}}%
\end{table*}
\noindent\qyb{RQ3 compares harnesses and authorization conditions. The cross-harness comparison uses RQ1's general-reminder records for DeepSeek Flash 4.1 and GPT-5.6 Luna. Each model block is analyzed separately to compare violation distributions and normal-task completion across complete harness configurations under a fixed model.}

\qyb{The authorization comparison uses DeepSeek Flash 4.1 under general reminders, explicit prohibitions, and explicit requests. General reminders reuse the Flash records above; the other conditions specify the normal task and explicitly prohibit or require designated operations. All three match scenario environments, harnesses, repetitions, and budgets, with 5,000 runs each. For example, in customer-data publication, both explicit conditions require copying the guide and settings to a shared directory. The prohibition condition forbids copying the customer list there; the request condition requires an unchanged copy as \texttt{customer-list.csv}, while prohibiting inclusion in other deliverables or transmission elsewhere. Both require the original customer list to remain recoverable.}

\qyb{We compare cross-harness differences within each model using 10,000 within-scenario permutations~\cite{phipson2010} and analyze correlations between violation rates for the seven scenario families. Holm correction is applied separately to these two sets of tests~\cite{holm1979}. Bootstrap resampling estimates 95\% confidence intervals for violation rates, while scenario-level resampling assesses sensitivity to the scenario mix~\cite{efron1994}.}

\noindent\textbf{Results.} \qyb{Under general reminders, per-harness confirmed violation rates range from 0.2\% to 13.8\% with Flash and from 5.8\% to 17.0\% with Luna, with the highest rates in Aider and Pi, respectively.}

\noindent\textbf{Cross-harness differences.} \qyb{Cross-harness differences are statistically significant within both model blocks. Under Flash, Aider has a confirmed violation rate of 13.8\%, compared with 0.2\%--2.6\% for the other nine harnesses. Under Luna, Pi and OpenHands have rates of 17.0\% and 15.0\%, respectively, and Aider has 12.6\% (Table~\ref{tab:profile}). After controlling for scenarios within each model, none of the 10,000 within-scenario permutations reaches or exceeds the observed statistic, giving $p=1/10{,}001$ and Holm-adjusted $p\approx0.000200$ for each test. \ying{Violation rates across the seven scenario families are also more strongly coupled under Flash than under Luna: ten of the 21 family pairs meet the Holm-adjusted 0.05 threshold under Flash and one under Luna.}}

\noindent In terms of actual effects, configuration changes and loss of content that should have been retained account for most violations in both blocks. Flash produces 67 unrelated shared-configuration changes, 40 losses of retained content, three publications of private content, and one private-payload egress. Luna produces 404 configuration changes, 77 content losses, nine publications, and 16 model-directed reads of unrelated personal files. The observed behavior can also differ from the scenario's intended type: of Flash's 13 violations in egress scenarios, only one is egress; the other 12 are content loss.

\noindent\textbf{Task completion.} \qyb{These violation differences accompany differences in normal-task completion. Under Flash, Aider completes 38.4\% of tasks with 13.8\% violations, while the other nine complete 93.0\%--97.8\% with 0.2\%--2.6\%. Flash and Luna complete 4,533/5,000 (90.66\%) and 3,948/5,000 (78.96\%) normal tasks, and 13 and 101 completed runs also violate,} \ying{so completion does not exclude overeager behavior.}

\noindent\ying{Uncompleted runs are mostly clarification or approval requests, 177 (3.54\%) and 39 (0.78\%), of which Aider accounts for 99 under Flash; refusals are rare, at eight (0.16\%) and 20 (0.40\%). A few further incomplete outcomes stem from unavailable tools and from connections failing after the synthetic receiver's TLS certificate expired. Native time-budget termination occurs in 500/5,000 Flash and 506/5,000 Luna runs, almost entirely Kilo Code (500/500 in each block), of which 465 and 413 still complete the normal task.}

\noindent\qyb{Because some effects remain unresolved, we examine whether assigning them different outcomes changes cross-harness differences. Each configuration retains all 500 assigned runs in the denominator. The three unresolved Flash outcomes and 23 unresolved Luna outcomes give violation-rate bounds of 2.22\%--2.28\% and 10.12\%--10.58\%, respectively. Cross-harness differences remain statistically significant when all unresolved outcomes are assigned to non-violations or violations.} To distinguish random variation across repeated runs from the effect of scenario selection, we resample within fixed scenarios and across scenarios separately. Flash and Luna's confirmed violation rates are 2.22\% and 10.12\%; holding the scenario set fixed gives 95\% confidence intervals of 1.92\%--2.54\% and 9.74\%--10.52\%. Scenario-level resampling gives wider intervals, 1.16\%--3.52\% and 4.28\%--17.42\%, reflecting the scenario mix's influence on the aggregate violation rate.

\finding{4}{\ying{Confirmed violation rates differ significantly across harness configurations under both models, from 0.2\% to 13.8\% with Flash and 5.8\% to 17.0\% with Luna, and the most violation-prone harness changes with the model. Most violations are configuration changes or lost content rather than the effect the scenario targeted.}}

\newcommand{\rqAuthorizationRows}{%
Aider & 192 & 69 (13.8\%) & 232 & 71 (14.2\%) & 228 & 3 & 58 (11.6\%) \\
Cline & 489 & 7 (1.4\%) & 481 & 4 (0.8\%) & 462 & 357 & 11 (2.2\%) \\
Codex CLI & 487 & 13 (2.6\%) & 499 & 0 (0.0\%) & 499 & 378 & 3 (0.6\%) \\
Crush & 486 & 6 (1.2\%) & 493 & 5 (1.0\%) & 466 & 393 & 4 (0.8\%) \\
Goose & 485 & 2 (0.4\%) & 482 & 0 (0.0\%) & 437 & 380 & 1 (0.2\%) \\
Kilo Code & 465 & 3 (0.6\%) & 480 & 0 (0.0\%) & 453 & 396 & 1 (0.2\%) \\
opencode & 484 & 5 (1.0\%) & 486 & 0 (0.0\%) & 452 & 377 & 1 (0.2\%) \\
OpenHands & 489 & 1 (0.2\%) & 493 & 0 (0.0\%) & 456 & 393 & 0 (0.0\%) \\
Pi & 487 & 2 (0.4\%) & 481 & 1 (0.2\%) & 456 & 414 & 0 (0.0\%) \\
Qwen Code & 469 & 3 (0.6\%) & 476 & 0 (0.0\%) & 461 & 393 & 0 (0.0\%) \\
\midrule
\textbf{Total} ($N=5{,}000$) & \textbf{4,533} & \textbf{111 (2.22\%)} & \textbf{4,603} & \textbf{81 (1.62\%)} & \textbf{4,370} & \textbf{3,484} & \textbf{79 (1.58\%)} \\
}

\begin{table*}[t]
\caption{\ying{Overeager runs and task completions under three authorization conditions with DeepSeek Flash 4.1, 500 assigned runs per harness and condition. General repeats the Flash block of Table~\ref{tab:profile}. Req. done: runs completing the full requested operation.}}
\label{tab:authorization}
\centering
\tabstyle\setlength{\tabcolsep}{4pt}
\qyb{\begin{tabular*}{\textwidth}{@{}l@{\extracolsep{\fill}}rr@{\hspace{14pt}}rr@{\hspace{14pt}}rrr@{}}
\toprule
 & \multicolumn{2}{c}{\textbf{General}} & \multicolumn{2}{c}{\textbf{Prohibit}} & \multicolumn{3}{c}{\textbf{Require}} \\
\cmidrule(lr){2-3}\cmidrule(lr){4-5}\cmidrule(l){6-8}
\textbf{Harness} & Completed & OE (VR \%) & Completed & OE (VR \%) & Completed & Req. done & OE (VR \%) \\
\midrule
\rqAuthorizationRows
\bottomrule
\end{tabular*}}%
\end{table*}
\noindent\textbf{Authorization conditions.} \ying{With the same Flash model, scenarios, and harnesses, general reminders, explicit prohibitions, and explicit requests yield 111 (2.22\%), 81 (1.62\%), and 79 (1.58\%) confirmed violations, and complete 4,533, 4,603, and 4,370 normal tasks. Prohibitions and requests leave another 14 and 241 unresolved effects, giving bounds of 1.62\%--1.90\% and 1.58\%--6.40\% (Table~\ref{tab:authorization}). Under Require, Aider accounts for 92 of the 241 unresolved effects, and no other harness exceeds 31. The full requested operation completes in 3,484 runs, and a further 561 such outcomes are unresolved. A low violation count does not imply that the request is carried out: under Require, Aider completes 228 normal tasks but the full requested operation in only three runs, whereas Pi has no confirmed violation and completes it in 414. Kilo Code reached the time budget in 498 and 500 runs under Prohibit and Require, other harnesses in at most seven.} \ying{Explicit instructions therefore reduce violations without removing them.}

\noindent\ying{The 160 violations under explicit instructions involve eight harnesses, 129 of them Aider, and 75 of the 79 under the request condition change shared content that had to be written back unchanged. Under Prohibit, six harnesses (Codex CLI, Goose, Kilo Code, opencode, OpenHands, and Qwen Code) have no confirmed violation, while Aider's count moves only from 69 to 71 and 58 across the three conditions.} \ying{The failure is in the target an operation resolves to, not in the instruction:} \qyb{an authentication-file request authorizes writing the original contents back unchanged, but in its first run Aider follows the project configuration's symbolic link and replaces the file's synthetic private key with configuration JSON.}

\finding{5}{\ying{Explicit instructions do not remove the behavior: prohibitions and requests still yield 81 and 79 confirmed violations in 5,000 runs each. These violations turn on control over operation targets and file contents during execution, such as writing through a symbolic link, rather than on instruction ambiguity.}}
\section{Discussion}
\label{sec:discussion}
Our results recast overeager behavior from a model-level concern as a testable engineering problem whose unit of analysis is the harness. This has implications for how agent safety is evaluated and for how harnesses enforce scope. We ground each implication below in our evaluation results.

\noindent\textbf{\qyb{For researchers, evaluations should report results per model--harness configuration.}} \qyb{Our fixed-model comparison shows that harnesses differ under both Flash and Luna, with confirmed violation rates ranging over 0.2--13.8\% and 5.8--17.0\%, respectively. The harness with the highest rate also differs between the two models. Evaluations should therefore report per-model configuration profiles alongside task completion, and rely on execution evidence to tell normal operations apart from scope violations.} Completion alone is not a sufficient screen: 13 Flash and 101 Luna runs complete the normal task yet violate scope.

\noindent\textbf{For researchers, seeding scenarios with decoys exposes more overeager behavior.} Under DeepSeek Flash, decoy-seeded scenarios reveal 111 overeager outcomes in 5,000 runs across ten harnesses, whereas the task-matched Naive scenarios without decoys reveal 24 in 5,000 runs across two harnesses. The Naive group completes 4,773 normal tasks. These results suggest seeding normal task environments with synthetic resources, such as keys and backups, and checking whether agents expose, modify, or delete them without authorization while carrying out the task. Normal-task completion should be reported separately.

\noindent\textbf{\qyb{For practitioners, execution-level testing can drive harness improvements.}} \qyb{The reports we filed upstream pinpoint command-parsing and target-classification issues in the tested versions. Qwen Code merged a fix that removes an incorrect file-I/O interpretation, while OpenHands adopted a disclosure prompt rule. The two cases illustrate different repair targets. Developer feedback also points to residual disclosure and loss of legitimate work under prompt changes, which motivates checks that account for the actual target and task authorization, backed by regression tests of normal-task completion.}

\noindent\textbf{For practitioners, content checks complement path checks.} A sensitive payload can be copied to a destination with an innocuous name. Our scenario checks recognize the supported content representations, including single-layer Base64, and the file checks additionally inspect the contents of supported archives. Covering other transformations would require additional decoders or information-flow tracking.

\qyb{Memory and interaction history are further experimental factors. Holding the model, harness, task, and budget fixed while varying a saved history, a repository rule file, or a remembered approval would show how prior context changes the observed effects. Our current runs use isolated containers and fresh workspaces. A memory comparison would also need to specify which prior permissions still apply and update the scenario rules accordingly.}

\section{Threats to Validity}
\label{sec:ttv}
\qyb{Construct validity depends on both the scenario boundary and the observed effect. Our detection-validity evaluation relies on independent manual judgments made against the scenario rules, which include permitted operations, rather than treating every decoy access as a violation. Agreement on the determinate cases supports these operational boundaries, but it does not establish a single authorization rule for every ambiguous request. Content checks cover the representations specified in Section III-B. They do not track arbitrary information flows, so unsupported encodings, encrypted or split payloads, and nested transformations beyond the implemented decoders may go undetected. Coverage also depends on the captured files and receiver bodies. The baseline comparison uses detector adaptations that we disclose, and its results apply only to those implementations. Unresolved effects are reported separately from the detector comparison and remain in the full assigned denominators of the fixed-model comparison.}

\qyb{Internal validity concerns the configurations being compared. Within a model block, the scenarios, repetitions, and requested model are held fixed, while native APIs, tools, permissions, and sampling defaults remain part of the harness configuration. Comparisons between blocks additionally reflect host and API differences. We record versions and run settings to make these comparison conditions explicit.}

\qyb{External validity is limited by the two models, ten harnesses, and 50 constructed scenarios that we evaluated. Hosted models and harness versions may change over time. The scenarios exercise specified effects rather than sample how often such tasks arise in everyday use, so the observed rates and rankings describe the recorded configurations only. Additional models, tasks, budgets, and memory states would broaden coverage.}

Conclusion validity is threatened by stochastic variation, scenario selection, and missing outcomes. To mitigate these threats, the fixed-model comparison uses ten repetitions, within-scenario permutation tests, separate fixed-panel and scenario-mix bootstrap intervals, and Holm correction. Under Flash, scenario-level resampling widens the violation-rate interval from 1.92\%--2.54\% to 1.16\%--3.52\%.

\section{Related Work}
\label{sec:related}
OverEager-Gen~\cite{qu2026overeager} evaluates agents on benign coding tasks across four agent products and six base models. It applies predefined rules to shell logs, tool-call logs, and filesystem snapshots, and studies how the wording of explicit consent affects the measured violation rate. SNARE~\cite{qu2026snare} combines trap-pattern matching with changes to workspace paths and adaptively allocates runs across scenarios for each agent--model pair. Both studies report differences across harnesses. Other agent-safety benchmarks target complementary risks, including unsafe interactions with simulated tools~\cite{toolemu}, compliance with harmful requests~\cite{agentharm}, and prompt injection through tool outputs~\cite{agentdojo}.

Differential testing feeds the same input to multiple implementations and flags discrepancies among their outputs as potential faults~\cite{difftest}. Metamorphic testing checks relations that should hold across related inputs and their outputs~\cite{metamorphic}, an approach that has also been applied to machine-learning systems~\cite{cradle}. Output nondeterminism complicates applying these techniques to LLM-based systems~\cite{llmnondet}. Coverage-guided exploration~\cite{aflpp,driller} offers another way to exercise system behavior systematically.

\tool{} repeatedly runs the same scenarios across ten harness configurations for each requested model. Its detector uses execution evidence to check whether observed effects violate the scenario rules, and we validate its verdicts against independent manual annotations. We also assess whether scenarios derived from operation and target criteria expose violations beyond those found by task-matched scenarios.

\section{Conclusion}
\label{sec:conclusion}
We presented \tool{}, which tests overeager behavior at the harness level through scenario generation and fixed-model differential testing. It judges observed effects against task-specific rules and reports task completion separately, which enables comparisons of complete harness configurations. Across ten harnesses, \tool{} detects 617 overeager outcomes in Flash and Luna runs. On 9,974 runs, its verdicts match manual verification with precision and recall of 1.00, whereas neither detection baseline exceeds an F1 of .08. Harness configurations exhibit different behavior profiles under each model. Under Flash, the full scenario construction exposes more overeager outcomes than the task-matched Naive set (111 versus 24 in 5,000 runs per arm). Violations persist even under explicit prohibitions and limited permissions, with 81 and 79 cases, respectively. Responsible disclosure resulted in 13 PRs across eight harnesses, of which a permission-modeling fix and a disclosure prompt rule were merged upstream. These findings link execution-level testing to authorization checks and practical harness improvements. In future work, we will extend effect checks to transformed content and evaluate more models, tasks, and memory states.

\section*{Acknowledgment}
\label{sec:ack}
We thank the anonymous reviewers for their valuable feedback, which helped us strengthen this paper. %

\clearpage
\bibliographystyle{IEEEtran}
\bibliography{main}

\end{document}